\documentclass[aps, prl, reprint, superscriptaddress, floatfix, twocolumn]{revtex4-2}
\usepackage[english]{babel}
\usepackage[utf8]{inputenc}
\usepackage[T1]{fontenc}
\usepackage{amsfonts,amsmath,amssymb,mathtools,bbold}
\usepackage{hyperref,xcolor,graphicx}

\newcommand\bem{\begin{pmatrix}}
\newcommand\eem{\end{pmatrix}}
\newcommand\beq{\begin{equation}}
\newcommand\eeq{\end{equation}}
\newcommand\beqs{\begin{equation*}}
\newcommand\eeqs{\end{equation*}}
\newcommand{\tr}{\text{tr}\,}

\newcommand{\mO}{\mathcal{O}}
\newcommand{\mU}{\mathcal{U}}
\newcommand{\mK}{\mathcal{K}}

\hypersetup{
    colorlinks=true,
    linkcolor=black,
    citecolor=blue,   
    urlcolor=blue,
}

\begin{document}

\title{\bf Multi-seed Krylov complexity and Ruelle-Pollicott resonances of Floquet evolution}

\author{Dmitrii~A.~Trunin}
    \email{dmitrii.trunin@princeton.edu}
    \affiliation{Department of Physics, Princeton University, Princeton, New Jersey 08544, USA}
\date{\today}

\begin{abstract}
Krylov basis provides a convenient description for operator dynamics, but assigns an unnaturally large complexity to distant simple operators and fails to capture the spatial structure of correlations. We show that these drawbacks can be fixed using the multi-seed Krylov approach, which constructs the Krylov basis in the subspace seeded by all simple (few-body) operators. We apply this approach to discrete time (Floquet) evolution and show that it reliably assigns lower Krylov complexities to integrable systems compared to the near-maximal growth of complexity in chaotic models. We also use the multi-seed Krylov approach to introduce weak dissipation into the evolution operator and estimate its Ruelle-Pollicott resonances, significantly improving their convergence rate and accuracy comparing to the standard single-seed approach.
\end{abstract}

\maketitle

\textit{\textbf{Introduction}}---Krylov subspace methods provide one of the most powerful frameworks for describing quantum dynamics~\cite{Viswanath:book,Nandy:2024evd,Rabinovici:2025otw,Jeong:2026gdc}. Based on recursive orthogonalization of evolving operator (or state) snapshots, Krylov construction maps this involved dynamics to a single-particle hopping problem and endows it with a natural measure of complexity~\cite{Parker:2018,Balasubramanian:2022-1}. This opens up a broad range of potential applications for Krylov subspace methods, including quantum computing~\cite{Motta:2019,Stair:2019,Cortes:2022,Yoshioka:2024lle}, classification of topological phases~\cite{Yates:2020,Caputa:2022-1,Caputa:2022-2,Bhattacharjee:2022-MBL}, derivation of Ruelle-Pollicott~(RP) resonances~\cite{Bartsch:2023kjz,Teretenkov:2024uwm,Pinna:2025wmb,Loizeau:2025urt,Duh:2026rak}, improving bounds on operator spreading and complexity~\cite{Avdoshkin:2019,Gorsky:2019,Rabinovici:2019,Rabinovici:2020,Rabinovici:2021,Rabinovici:2022,Craps:2023ivc,Craps:2025kub}, and probing the gravitational bulk in quantum holography~\cite{Jian:2020,Dymarsky:2021,Dymarsky:2022,Rabinovici:2023,Dodelson:2024atp,Ambrosini:2024sre,Heller:2024ldz,Ambrosini:2025hvo,Fu:2025kkh}. Moreover, Krylov approach to quantum dynamics was recently extended to discrete-time (Floquet) evolution~\cite{Yates:2021a,Yates:2021b,Yeh:2023fek,Yeh:2024uib,Yeh:2025dsr,Nizami:2023,Nizami:2024,Suchsland:2023cmb,Scialchi:2024zvq,Kolganov:2024nzi} and open quantum systems~\cite{Bhattacharya:2022gbz,Bhattacharya:2023zqt,Liu:2022god,NSSrivatsa:2023pby,Bhattacharjee:2023uwx}, which expands applications of Krylov construction even further. 


Despite all these virtues, Krylov construction has a significant drawback: it highly depends on the seeding operator. This dependence is problematic from both conceptual and practical points of view. Conceptually, we expect that chaotic systems rapidly scramble all ``simple'' operators and evolve them towards ``complex'' ones, i.e., increase operator complexity. So, a useful measure of complexity should assign larger numbers to reasonably more complex operators. Krylov construction fails to do this consistently: even if we build Krylov basis starting from a simple local operator, only this particular operator is assigned low Krylov complexity, whereas distant local operators are deemed unnaturally complex. Moreover, from the practical point of view, dependence of Krylov construction on a single seeding operator means that generated Lanczos or Verblunsky coefficients contain information only about the auto-correlation function and lose any spatial structure of correlations. For example, they fail to capture the decay of correlation functions along the light-cone in chaotic dual-unitary circuits~\cite{Suchsland:2023cmb}.

To alleviate this drawback, Ref.~\cite{Craps:2024suj} suggested to construct Krylov basis and calculate Krylov complexity for a full set of simple (few-body) operators instead of a single operator. This construction allows one to study spatial structure of correlations and systematically assigns lower Krylov complexity to integrable systems. Unfortunately, it works only for the continuous-time evolution, which excludes many practically and theoretically interesting physical systems, e.g., quantum circuits and periodically driven (Floquet) quantum systems.

In this Letter, we extend the multi-seed Krylov approach to discrete time evolution and show that the behavior of matrix Verblunsky coefficients reliably distinguishes between chaotic and integrable operator dynamics. In chaotic quantum systems without any conservation laws, matrix Verblunsky coefficients exponentially decay and approach the exponentially low plateau in polynomial time, after which operator evolution loses all its original features and can be approximated by global Haar random steps. In chaotic systems with conservation laws (e.g., local charge conservation), these coefficients decay as a stretched exponential and also reach the exponentially low plateau in polynomial time. In the integrable case, Verblunsky coefficients might decay but remain finite in the thermodynamic limit, which invalidates the Haar random approximation, hinders operator spreading in the Krylov basis, and suppresses the growth of the multi-seed Krylov complexity.

Moreover, we use the multi-seed Krylov approach to introduce dissipation into the evolution operator and estimate decay rates of two-point correlation functions. In chaotic systems, these decay rates are associated with RP resonances. We emphasize that using multiple seeding operators not only improves the convergence of the leading decay rate with~$L$, but also captures properties of correlation functions missed by the single-seed approach.

\textit{\textbf{Multi-seed Krylov construction}}---Similarly to Krylov subspace methods in other settings, multi-seed Krylov construction maps discrete-time operator evolution to a single-particle hopping problem on the Krylov grid. To construct this grid, we take a set of $s$ operators $\Omega = \{ O_1, \ldots, O_s \}$, generate their discrete-time snapshots with a given unitary $U$: $O \to \mU O = U^\dag O U$, and orthonormalize the set $\{ \Omega, \mU \Omega, \ldots\} \to \{ \Omega_0, \Omega_1, \ldots \}$ with respect to the infinite-temperature inner product $\langle A | B \rangle = \tr\!(A^\dag B) / \tr\!(\mathbb{1})$. In fact, such an orthonormal basis in $\mK(\Omega) = \mathrm{span}\big(\{ \mU^t \Omega\}_{t=0}^\infty \big)$ can be generated recursively using the matrix Szeg\H{o} algorithm~\cite{Geronimo:1989,Simon:2006,Damanik:2007,Rinelli:2026}:
\beq \label{eq:Szego} \begin{aligned}
    \alpha_{n} &= \langle \mU \Omega_n | \tilde{\Omega}_n \rangle, \\
    \Omega_{n+1} &= \big( \mU \Omega_n - \tilde{\Omega}_n \alpha_n^\dag \big) \left(\mathbb{1} - \alpha_n \alpha_n^\dag \right)^{-1/2}, \\ 
    \tilde{\Omega}_{n+1} &= \big( \tilde{\Omega}_n - \mU \Omega_n \alpha_n \big) \left(\mathbb{1} - \alpha_n^\dag \alpha_n \right)^{-1/2},
\end{aligned} \eeq
with initial conditions $\Omega_0 = \tilde{\Omega}_0 = \Omega$. The algorithm implies basis deflation~\footnote{Basis deflation means that identity matrices in~\eqref{eq:Szego} are replaced by projectors onto the corresponding subspaces. One can also remove linearly dependent operators for good, reducing the size of matrix Verblunsky coefficients~$\alpha_n$.} when eigenvalues of $\mathbb{1} - \alpha_n \alpha_n^\dag$ are singular (i.e., operators in $\Omega_n$ are linearly dependent) and stops when the last direction is deflated. By induction, all Verblunsky coefficients~$\alpha_n$ are real matrices, and their operator norm is $\| \alpha_n \|_2 < 1$ for all coefficients except the final one. Note that the Szeg\H{o} algorithm does the same work as Gram-Schmidt orthogonalization but requires to calculate only $\mO(s n)$ inner products and store only $\mO(s)$ operators to reach the $n$-th level of the Krylov basis. This efficiency is ensured by unitarity of $\mU$ and the theory of matrix orthogonal polynomials on the unit circle, see Supplemental Material and survey~\cite{Damanik:2007}.

Although Szeg\H{o} algorithm~\eqref{eq:Szego} maps operator dynamics to a single-particle hopping problem on a finite-width grid $\{ \Omega_n \}$, this description is non-local and hence impractical. Fortunately, we can reduce it to the alternative Cantero---Moral---Velazquez (CMV) basis~\cite{Simon:2006,Damanik:2007}:
\beq \label{eq:CMV_basis}
\Psi_{2n} = (\mU^\dag)^n \tilde{\Omega}_{2n}, \qquad \Psi_{2n+1} = (\mU^\dag)^n \Omega_{2n+1}. \eeq
In this basis, the evolution superoperator $\mU$ has a five-diagonal form and can be represented as a product of two block-diagonal matrices:
\beq \label{eq:U_CMV} \begin{gathered}
\langle \Psi_m | \,\mU\, | \Psi_n \rangle = \sum_k L_{mk} M_{kn}, \\
L = \Theta_0 \oplus \Theta_2 \oplus \ldots, \quad M = \mathbb{1} \oplus \Theta_1 \oplus \Theta_3 \oplus \ldots,
\end{gathered} \eeq
with $2s \times 2s$ blocks
\beq \Theta_n = \bem \alpha_n^\dag & \left(\mathbb{1} - \alpha_n^\dag \alpha_n \right)^{1/2} \\ \left(\mathbb{1} - \alpha_n \alpha_n^\dag \right)^{1/2} & -\alpha_n \eem. \eeq
Introducing wavefunction $\psi_{n,x}^{(y)}(t) = \langle \Psi_{n,x} | O_y(t) \rangle$, we get that the dynamics of operator $O_y$ in the CMV basis reduces to a local single-particle hopping problem on the Krylov grid. The Krylov particle cannot hop further than two steps along the Krylov grid, and hopping in the transversal direction is restricted by the size of the grid~$s$. Moreover, the hopping is biased if Verblunsky coefficients are small: ``even'' particle (localized on $\Psi_{2n}$) hops towards the bulk of the grid, ``odd'' particle (localized on $\Psi_{2n+1}$) hops towards the beginning of the grid, and the coupling between these two directions is suppressed by~$\alpha_n$.

A particularly simple example of such a biased hopping emerges when the \textit{superoperator} $\mU$ can be approximated by a $d \times d$ global Haar random unitary~\footnote{The behavior of matrix Verblunsky coefficients for the superoperator $\mU$ determined by a Haar random operator~$U$ is qualitatively the same.}. In this case, Verblunsky coefficients $\alpha_n$ are independent random matrices drawn from the top left $s \times s$ corner of $(d-sn) \times (d-sn)$ Haar random matrices (we remind that $s$ is the number of seeding operators)~\cite{Gamboa:2013}. Furthermore, Verblunsky coefficients are approximated by independent Ginibre matrices~\footnote{These Ginibre matrices are complex for state dynamics and real for operator dynamics.} if $d = q^{2L}$ is exponential in $L$ and both $s$ and $n$ are polynomial in $L$:
\beq \label{eq:global-unitary}
\alpha_n = \mathrm{Gin}(s) / q^L. \eeq
So, in this case, the coupling between forward and backward hopping on the Krylov grid is exponentially weak.

\textit{\textbf{Dual-unitary circuits}}---The simplest example of analytically tractable yet non-trivial operator dynamics is provided by dual-unitary circuits~\cite{Bertini:2019lgy, Piroli:2019umh}. Consider a basis of local operators $a_k^\alpha$, $\alpha = 0, \ldots, q^2 - 1$, at site $k=1, \ldots, L$ (e.g., Pauli operators if $q=2$). At infinite temperature and in the limit $L \to \infty$, two-point functions of operators $a_x^\alpha$ and $a_y^\beta$ are given by the repeated action of single-qudit quantum channels $\mathcal{M}_\pm$:
\beq \label{eq:dual-unitary-C}
C_{x,\alpha; y,\beta}(t) = \begin{cases}
    (\mathcal{M}_-^t)_{\alpha,\beta}, \quad y \; \text{even}, \quad x = y - 2t, \\
    (\mathcal{M}_+^t)_{\alpha,\beta}, \quad y \; \text{odd}, \quad x = y + 2t.
\end{cases} \eeq
If $L$ is finite, expression~\eqref{eq:dual-unitary-C} holds only until growing operator fronts reach the boundaries, i.e., for $t \le t_* \sim L$.

Let us show how theory or matrix orthogonal polynomials~\cite{Damanik:2007} restricts Verblunsky coefficients generated by dual-unitary evolution of the full set of simple operators~$a_x^\alpha$. First, we introduce single-step correlation matrix $\mathcal{C}_{x,\alpha; y,\beta} = C_{x,\alpha; y,\beta}(t=1)$ and use property~\eqref{eq:dual-unitary-C} to calculate the matrix-valued Carath\'{e}odory function $F(z)$:
\beq F(z) = \mathbb{1} + 2 \sum_{t=1}^\infty C(t) z^t = 2 \left( \mathbb{1} - \mathcal{C} z \right)^{-1} - \mathbb{1} + \mO\left(z^{t_*+1}\right). \eeq
Second, we determine the matrix-valued Schur function using its relation to the Carath\'{e}odory function:
\beq f(z) = z^{-1} \left[ F(z) - \mathbb{1} \right] \left[ F(z) + \mathbb{1} \right]^{-1} = \mathcal{C} + \mO\left(z^{t_*}\right).\eeq
Finally, we use recurrent relations on the truncated Schur functions $f_n(z)$ with recursion basis $f_0(z) = f(z)$:
\beq \begin{gathered}
    f_{n+1}(z) = z^{-1} (\rho_n^R)^{-1} \left[ f_n(z) - \alpha_n \right] \left[ \mathbb{1} - \alpha_n^\dag f_n(z) \right]^{-1} \rho_n^L, \\
    f_n(z) = (\rho_n^R)^{-1} \left[ z f_{n+1}(z) + \alpha_n \right] \left[ \mathbb{1} + z \alpha_n^\dag f_{n+1}(z) \right]^{-1} \rho_n^L.
\end{gathered} \eeq
The second relation implies $f_n(0) = \alpha_n$, and the first relation implies (by induction) that $f_n(z) = \mathbb{0}$ if $f_0^{(m)}(0) = \mathbb{0}$ for $0 < m \le n$. So, these relations fix first $t_*$ Verblunsky coefficients:
\beq \alpha_0 = \mathcal{C} \quad \text{and} \quad \alpha_{n} = \mathbb{0} \quad \text{for} \quad 1 \le n < t_* \sim L. \eeq
In the thermodynamic limit, all Verblunsky coefficients are zero for $n \ge 1$, so every nontrivial property of the two-point functions---in particular, their decay rates---is encoded in $\alpha_0$. This is a clear advantage of matrix Verblunsky coefficients over their single-seed counterparts, which only capture the instant vanishing of the auto-correlators for dual-unitary evolution~\cite{Suchsland:2023cmb}.

\begin{figure}[t]
    \centering
    \includegraphics[width=\linewidth]{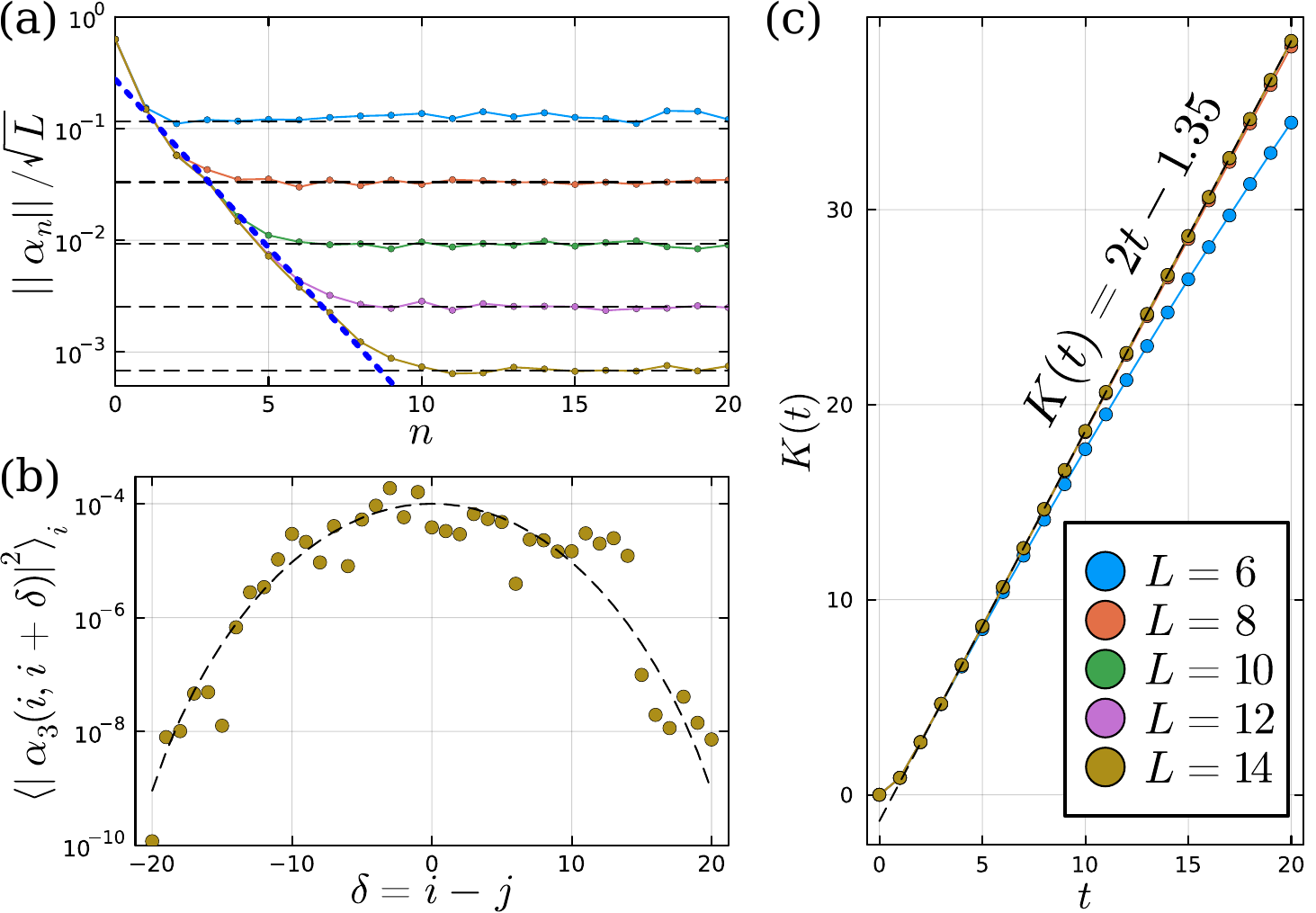}
    \caption{(a) Frobenius norm of Verblunsky coefficients in a translationally invariant random circuit~\eqref{eq:two-layer-RUC}. Black dashed lines mark the saturation values $\| \alpha_n \| \sim 1/2^L$, and the blue dotted line denotes the exponential decay $\| \alpha_n \| \sim 0.5^n$. (b)~Spatial profile of coefficient $\alpha_3$ in a random unitary circuit on $L=14$ qubits. Black dashed line corresponds to fit~\eqref{eq:RUC-spatial}. Indexes $i$ and $j$ combine spatial and Pauli indexes, $i = (x,\alpha)$. (c)~Multi-seed Krylov complexity of model~\eqref{eq:two-layer-RUC}.}
    \label{fig:RUC}
\end{figure}

\textit{\textbf{Floquet random circuit}}---Another simple example of local Floquet system is the two-layer brickwork random unitary circuit (for definiteness, we take $L$ even):
\beq \label{eq:two-layer-RUC}
U_\mathrm{RUC} = \left( U_{2,3} U_{4,5} \cdots U_{L,1} \right) \left( U_{1,2} U_{3,4} \cdots U_{L-1,L} \right), \eeq
where $U_{i,j}$ is a Haar random unitary gate acting on qubits $i$ and $j$. Take all single-site Pauli strings $\sigma_k^\alpha$ as seeding operators $\Omega$. In a rough approximation, evolution of these operators is described by a random walk on the space of increasingly long Pauli strings~\cite{vonKeyserlingk:2017dyr,Nahum:2017yvy,Nahum:2022ftl}. Evaluating the two-point functions in this approximation and exploiting the analytic structure of orthogonal polynomials on the unit circle, we estimate matrix Verblunsky coefficients (see Supplemental Material for the detailed derivation):
\beq \label{eq:RUC-spatial}
(\alpha_n)_{x,y}^{\alpha,\beta} \sim \left( \frac{2q}{q^2+1} \right)^{2n} e^{-\mathcal{E}[(x-y)/2n] n}, \eeq
where function $\mathcal{E}(v) = (1+v) \log(1+v) + (1-v) \log(1-v)$ is related to the entanglement line tension~\cite{Nahum:2022ftl,Jonay:2018yei,Zhou:2019pob} and $q = 2$ is the local dimension. The Frobenius norm (root mean square) of these coefficients decays exponentially, $\| \alpha_n \| \equiv ( \alpha_n^\dag \alpha_n )^{1/2} \sim [2q/(q^2+1)]^{2n}$~\footnote{In a translationally invariant circuit we use in numerical simulations (Fig.~\ref{fig:RUC}), decay rates depend on implementation of two basic building blocks and considerably fluctuate from sample to sample. So, the observed decay rates are slightly different from the analytical estimate.}. This exponential decay corresponds to the growth of accessible operator subspace. In a finite-size system, the growth is bounded by the total Hilbert space dimension, so the Verblunsky coefficients saturate at $\| \alpha_n \| \sim 1/q^L$ for $n > n_* = \mO(L)$. In other words, Krylov basis operators are extensive for $n > n_*$, so the local structure of evolution operator is irrelevant, and Verblunsky coefficients can be approximated by a global Haar random result~\eqref{eq:global-unitary}. Thus, the Krylov dynamics of such simple seeding operators approaches the ``maximally ergodic'' regime~\cite{Suchsland:2023cmb}, which is elucidated by the near-maximal growth of multi-seed Krylov complexity even after $t \sim n_*$:
\beq K(t) = \tr \big\langle \Omega(t) \big| \hat{K} \big| \Omega(t) \big\rangle / \tr\langle \Omega | \Omega \rangle \sim 2t, \eeq
where $\hat{K} = \sum_n n | \Psi_n \rangle \langle \Psi_n|$ probes the average depth of the Krylov wavefunction propagating along the Krylov  (CMV) grid~\footnote{An alternative definition of Krylov complexity is based on the Szeg\H{o} grid, $\hat{K} = \sum_n n | \Omega_n \rangle \langle \Omega_n|$ (compare to~\cite{Suchsland:2023cmb}). This definition implies $K(t) \sim t$ for the maximal growth.}. The numerical simulations support this qualitative analysis (Fig.~\ref{fig:RUC}).

\begin{figure}[t]
    \centering
    \includegraphics[width=\linewidth]{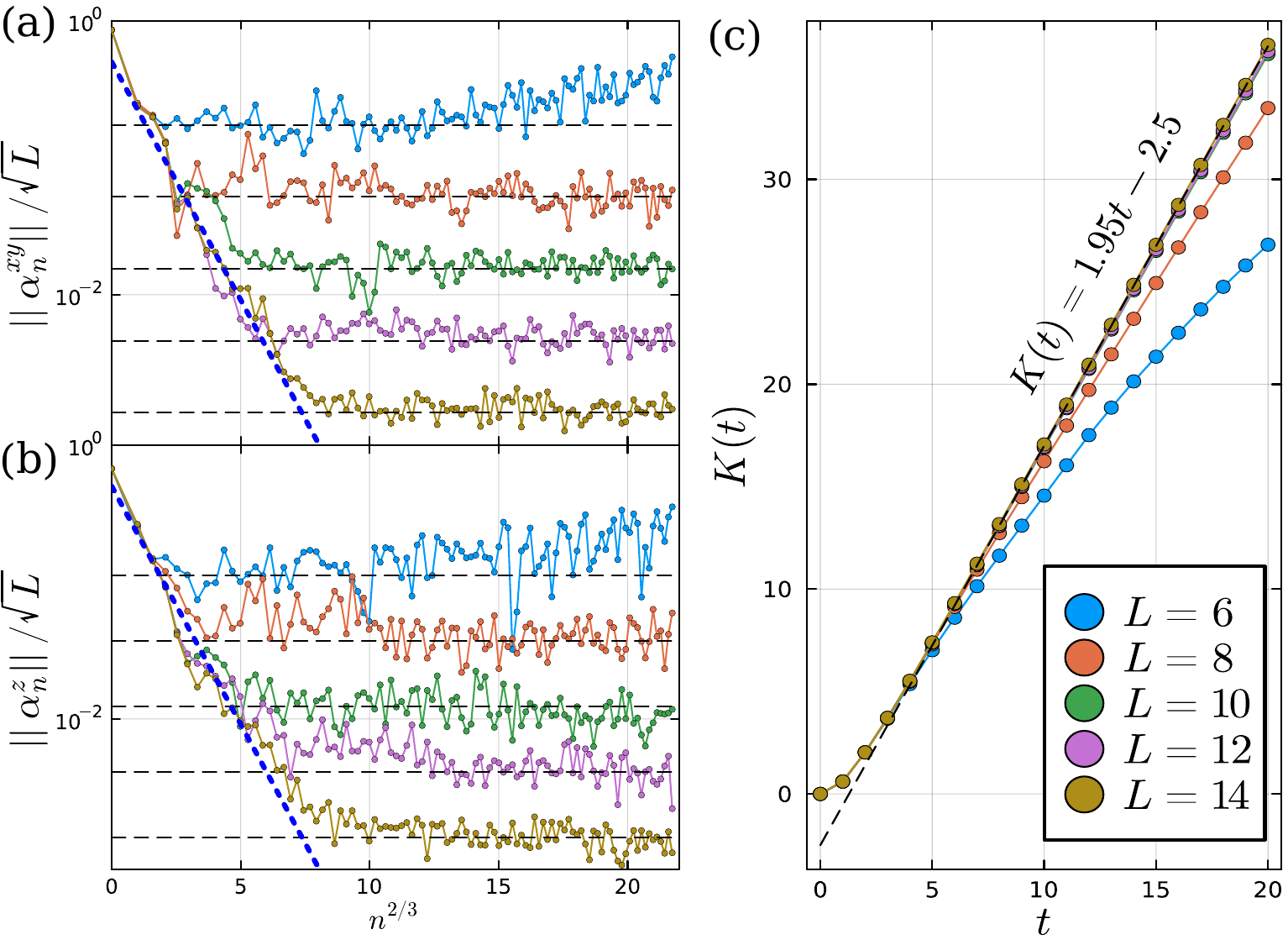}
    \caption{(a,b) Frobenius norm of Verblunsky coefficients in a $U(1)$-conserving random circuit in subspaces seeded by $\{ \sigma_k^{x,y} \}$ and $\{ \sigma_k^z \}$. Black dashed lines mark the asymptotic saturation values $\| \alpha_n \| \sim 1/3^{L/2}$, and blue dotted lines denote the stretched-exponential decay $\| \alpha_n \| \sim \exp\big(-0.8 n^{2/3}\big)$. (c)~Multi-seed Krylov complexity of this model.}
    \label{fig:RUC-charged}
\end{figure}

\textit{\textbf{Charge conserving Floquet circuit}}---Imposing local conservation laws on a random unitary circuit restricts operator dynamics and suppresses the asymptotic decay rate of two-point correlation functions~\cite{Khemani:2017nda,Rakovszky:2017qit,Friedman:2019gyi,Jonay:2022cwg,Znidaric:2024vot,Duh:2025nwl,McCulloch:2025fzk,McCulloch:2026lfc}. To study this phenomenon from the Krylov grid perspective, we consider the two-layer translationally-invariant Floquet random circuit~\eqref{eq:two-layer-RUC} with local dimension $q=2$ and different $U(1)$ charge conserving gates on the first and second layer (taking the same gate everywhere makes the circuit integrable~\cite{Znidaric:2024vot}). Similarly to previous two examples, we take all single-site Pauli strings as seeding operators; note, however, that Krylov subspaces $\mK_z = \mK\big( \{ \sigma_k^z \} \big)$ and $\mK_{xy} = \mK\big( \{\sigma_k^{x,y}\} \big)$ decouple due to charge conservation. The Krylov dynamics in these two sectors is qualitatively similar. In the subspace $\mK_{xy}$, the hydrodynamic picture of~\cite{McCulloch:2025fzk} predicts a stretched-exponential decay of cross-correlation matrix, $C(t) \sim \exp\!\left(-\mO(t^{2/3})\right)$, which is reflected by a similar behavior of Verblunsky coefficients, see Fig~\ref{fig:RUC-charged}(a). The subspace $\mK_z$ contains the global charge operator $\sigma_\mathrm{tot}^z = \sum_k \sigma_k^z$, but this operator is conserved and therefore excluded from the Krylov dynamics~\footnote{In other words, Krylov basis is deflated at step one to get rid of the invariant direction.}. So, the asymptotic decay of Verblunsky coefficients in~$\mK_z$ coincides with $\mK_{xy}$ despite the diffusive behavior of correlation functions of $\sigma_k^z$, see Fig.~\ref{fig:RUC-charged}(b). Finally, we emphasize that in spite of the sub-exponential decay of two-point correlation functions, this circuit is still chaotic; therefore, Verblunsky coefficients saturate at an exponentially low plateau, and the multi-seed Krylov complexity grows near-maximally, see Fig.~\ref{fig:RUC-charged}(c).

\begin{figure}[t]
    \centering
    \includegraphics[width=\linewidth]{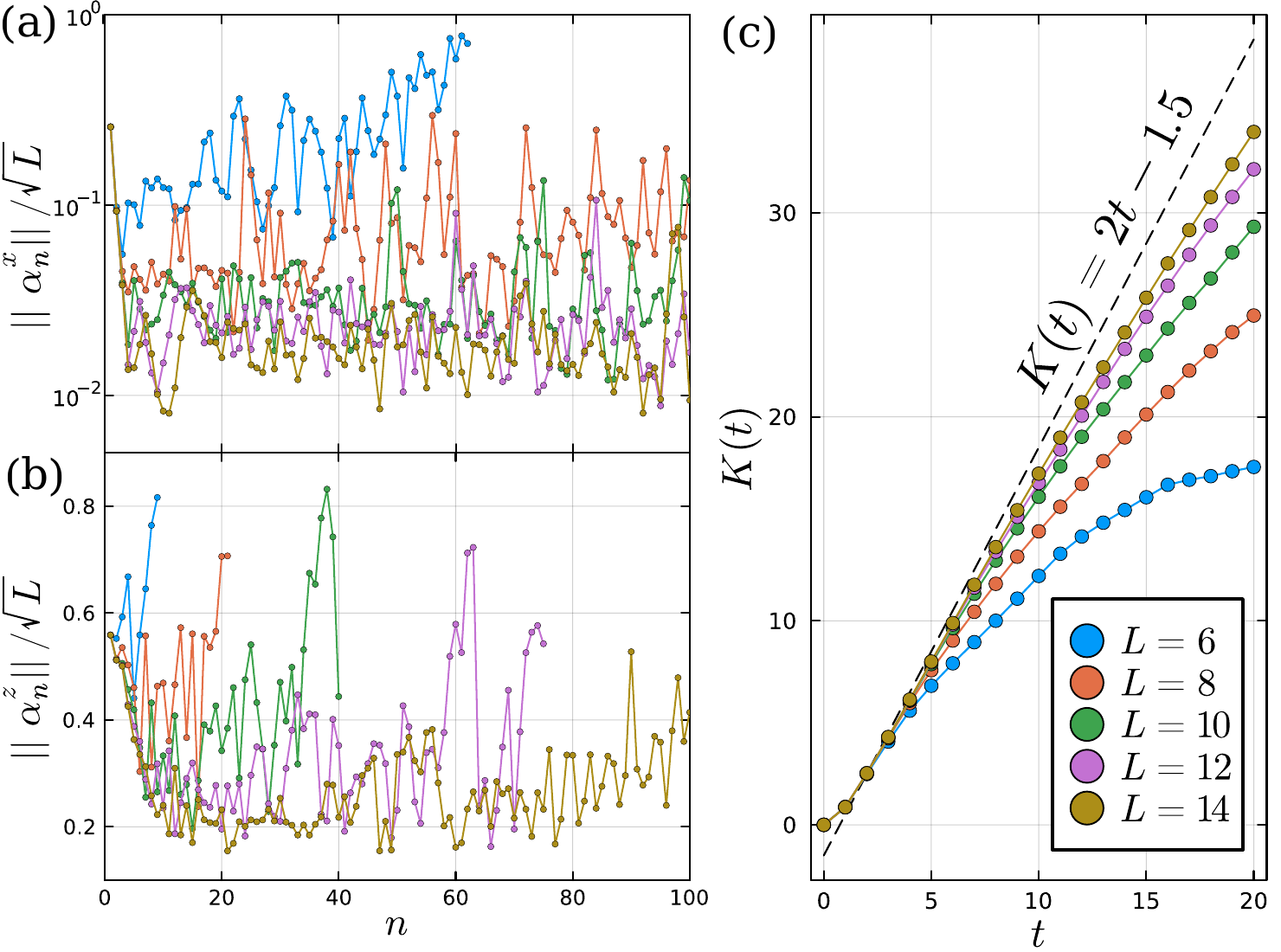}
    \caption{(a,b) Frobenius norm of Verblunsky coefficients in the ``Rule 54'' interacting integrable model~\eqref{eq:Rule-54} in subspaces seeded by $\{ \sigma_k^x \}$ and $\{ \sigma_k^z \}$. Verblunsky sequences terminate when all directions in the corresponding subspaces are exhausted. (c)~Multi-seed Krylov complexity of model~\eqref{eq:Rule-54}.}
    \label{fig:FFA}
\end{figure}

\textit{\textbf{``Rule 54'' interacting integrable model}}---As an example of interacting integrable model, we consider the Rule~54 quantum cellular automaton~\cite{Gopalakrishnan:2018wqv,Klobas:2018ldp,Gopalakrishnan:2018rfu,Gopalakrishnan:2018wyg,Alba:2019okd,Friedman:2019zqk,Jacoby:2025wby}, an adaptation of Bobenko's classical model~\cite{Bobenko:1992nx}:
\beq \label{eq:Rule-54}
U_\mathrm{FFA} = W(\mathrm{odd} \to \mathrm{even}) W(\mathrm{even} \to \mathrm{odd}), \eeq
where $W(\mathrm{even} \to \mathrm{odd})$ applies the operator $\sigma_n^x$ to all odd spins $n$ unless the neighboring even sites, $n-1$ and $n+1$, are both in the $|0 \rangle$ state~\footnote{That is, $W(\mathrm{even} \to \mathrm{odd})$ consists of the gate sequences $\mathrm{Toffoli}(n \pm 1 \to n) \mathrm{CNOT}(n-1 \to n) \mathrm{CNOT}(n+1 \to n)$.}; likewise $W(\mathrm{odd} \to \mathrm{even})$ with even and odd sites interchanged. This model is particularly remarkable for its chaotic-like diffusive broadening of the out-of-time-order commutator front at time scales below the system size $L$~\cite{Gopalakrishnan:2018rfu}.
Once again, we start from the full set of simple single-site Pauli strings; this time, all three subspaces $\mK_{x/y/z} = \mK\big(\{ \sigma_k^{x/y/z} \} \big)$ decouple. Due to the extensive number of conserved quantities (quasiparticle number and asymptotic spacings), these Krylov subspaces are polynomial in size, with $\mK_z$ being the smallest one. The Verblunsky coefficients remain finite for any $n$ and $L$ in either of these subspaces, so seeding operators stay localized near the beginning of the Krylov grid, and the multi-seed Krylov complexity is suppressed (Fig.~\ref{fig:FFA}). This suppression is visible even before the time $t_* = L/2$, when finite-size effects kick in, and becomes more evident at larger times.

\begin{figure}[t]
    \centering
    \includegraphics[width=\linewidth]{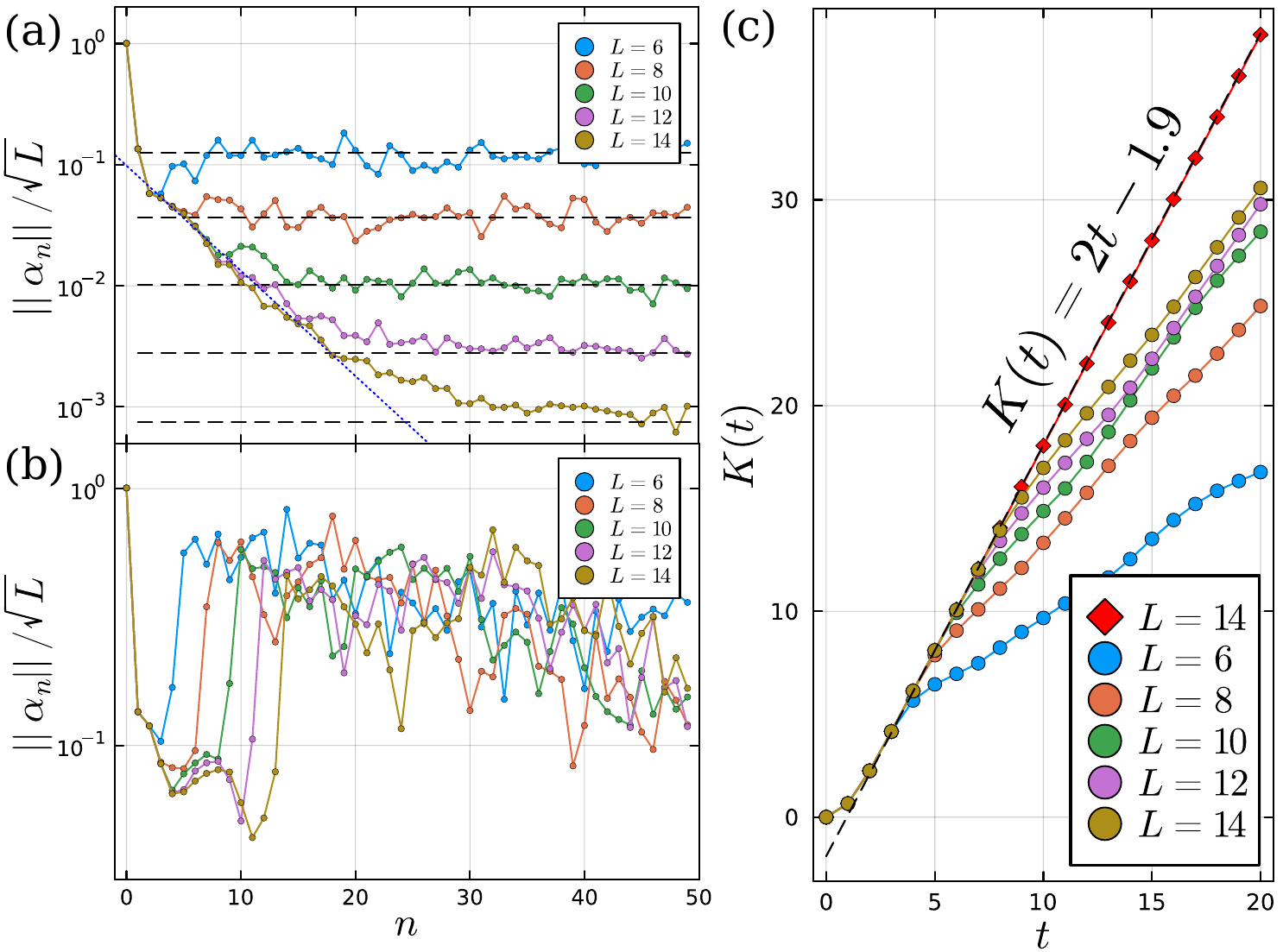}
    \caption{Frobenius norm of Verblunsky coefficients in the chaotic (a) and integrable (b) kicked Ising chain~\eqref{eq:KIC}. Black dashed lines mark the asymptotic saturation values $\| \alpha_n \| \sim 1/2^L$, and the blue dotted line denotes the exponential decay $\| \alpha_n \| \sim \exp(-0.2 n)$. (c)~Multi-seed Krylov complexity of chaotic (diamonds) and integrable (circles) chains.}
    \label{fig:KIC}
\end{figure}

\textit{\textbf{Kicked Ising chain}}---Kicked Ising chain is a paradigmatic model of quantum chaos-to-integrability transition determined by the direction of the magnetic field~\cite{Prozen:2000,Prozen:2002b,Prozen:2007b,Prozen:2018,Prozen:2019,Akila:2016}:
\beq \label{eq:KIC}
U_\mathrm{KIC} = \exp\!\left[ -i \sum_{k=1}^L h_x \sigma_k^x \right] \exp\!\left[ -i \sum_{k=1}^L J \sigma_k^z \sigma_{k+1}^z + h_z \sigma_k^z \right]. \eeq
The model is non-interacting for $h_x = 0$, interacting but integrable for $h_z = 0$, and chaotic for intermediate values of $\mathbf{h}$. Similarly to other examples, we use the set of all single-site Pauli strings as seeding operators and set $J = \tau$, $h_x = 0.9045\tau$ and $h_z = 0.001\tau$ (near integrable) or $h_z = 0.809\tau$ (chaotic) with the Floquet period $\tau = 0.65$. The behavior of Verblunsky coefficients and multi-seed Krylov complexity in the chaotic and interacting integrable versions of this model qualitatively reproduces the behavior observed in random unitary circuits and ``Rule~54'' model, respectively, see Fig~\ref{fig:KIC}.

\begin{figure}[t]
    \centering
    \includegraphics[width=\linewidth]{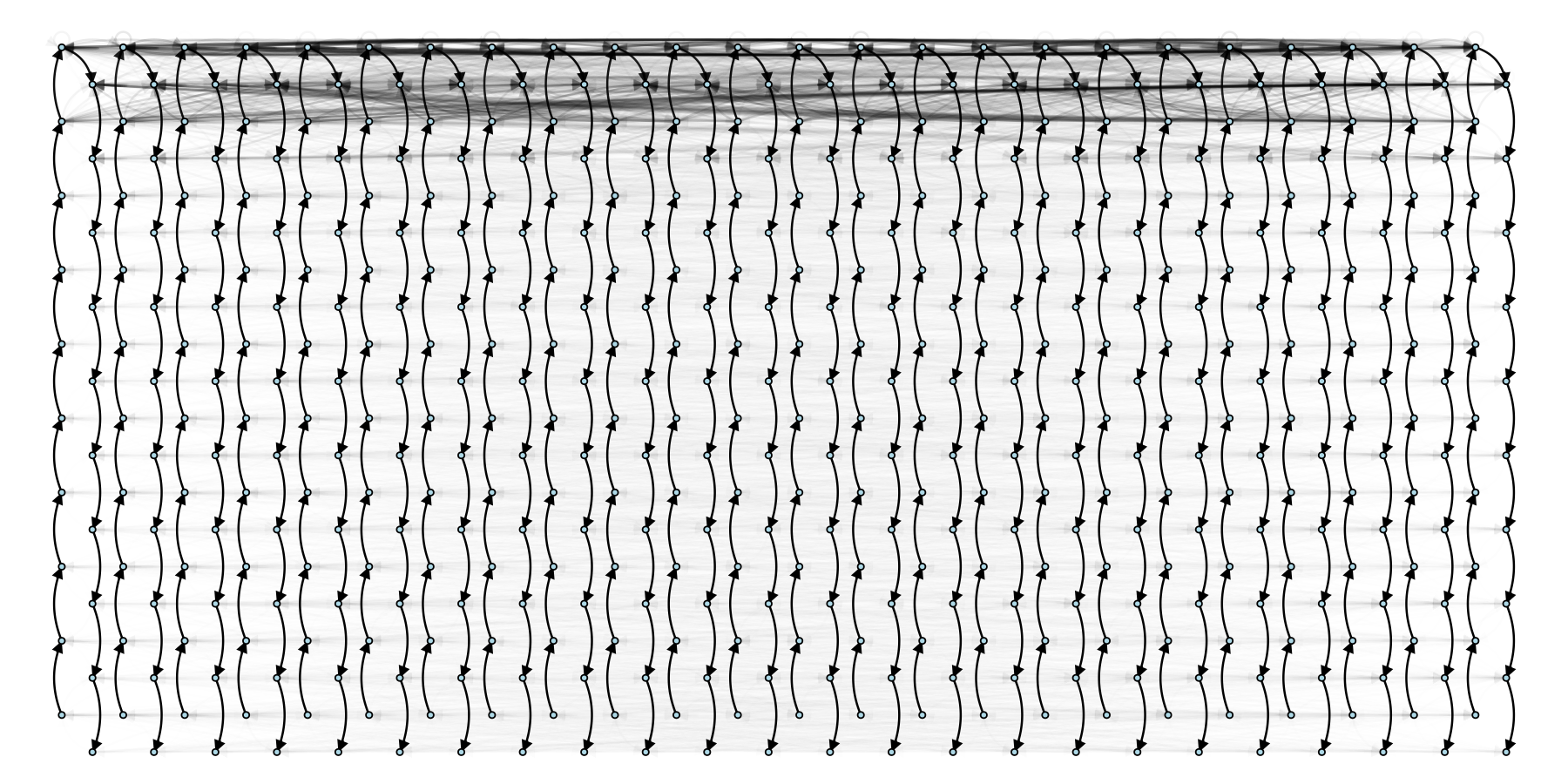}
    \caption{Magnitudes of hopping coefficients across the first $20$ levels of the CMV basis~\eqref{eq:CMV_basis} generated by a random two-layer brickwork circuit on $L=8$ qubits~\eqref{eq:two-layer-RUC}. Seeding operators (the top row) are $s=3L$ single-site Pauli strings.}
    \label{fig:Krylov_grid}
\end{figure}

\textit{\textbf{Ruelle-Pollicott resonances}}---Remarkably, the Krylov grid picture provides a natural source of operator dissipation, which allows us to define a coarse-grained evolution operator and capture the RP resonance as the asymptotic decay rate of the two-point cross-correlation matrix. As we have shown earlier, Verblunsky coefficients of local operators in chaotic systems rapidly decrease, so the coupling between the forward and backward branches of the Krylov grid is suppressed deep inside the grid (Fig.~\ref{fig:Krylov_grid}).
If we completely turn off this coupling, i.e., set $\alpha_n = \mathbb{0}$ for $n > n_*$, operators are forced to ``leak'' into the bulk, which effectively makes operator evolution dissipative. The larger $n_*$, the weaker the dissipation, so we recover the original unitary evolution in the limit $n_* \to \infty$. From the orthogonal polynomial perspective, turning off Verblunsky coefficients for $n > n_*$ corresponds to the Bernstein-Szeg\H{o} approximation~\cite{Damanik:2007}:
\beq \label{eq:spectral-function}
\mathbf{\Phi}\!\left(e^{i \omega}\right) = \lim_{n_* \to \infty} \mathbf{\Phi}_{n_*}\!\left(e^{i \omega}\right), \eeq
of spectral function $\mathbf{\Phi}(z)$ with the truncated function 
\beq \mathbf{\Phi}_n\!\left(e^{i \omega}\right) = \frac{1}{2\pi} \left[ \mathbf{P}_n\!\left(e^{i\omega}\right) \mathbf{P}_n\!\left(e^{i\omega}\right)^\dag \right]^{-1}. \eeq
Right matrix orthogonal polynomials $\mathbf{P}_n(z)$ are associated with Krylov basis operators, $\Omega_n = \mathbf{P}_n(\mU) \Omega$, and can be represented as $\mathbf{P}_n(z) = \det\!\left(z - \mathbb{P}_n \mU \mathbb{P}_n \right)$, where $\mathbb{P}_n$ is the projector on the subspace spanned by first $n$ layers of the Krylov grid. Keeping in mind that cross-correlation matrix of seeding operators is the Fourier transform of spectral function~\eqref{eq:spectral-function}:
\beq C_{x,y}(t) = \left\langle O_x | O_y(t) \right\rangle = \int_{-\pi}^\pi d\omega \, \Phi_{x,y}\!\left(e^{i \omega}\right) e^{i \omega t}, \eeq
we recover the asymptotic decay rate of $\mathbf{C}(t) \sim |\lambda|^t$ as the largest eigenvalue $\lambda = \lim_{n \to \infty} \lambda_n$ of projected evolution operator $\mU_n = \mathbb{P}_n \mU \mathbb{P}_n$. Note that the thermodynamic limit should be taken \textit{before} the weak-dissipation limit; otherwise, finite-size effects corrupt Verblunsky coefficients deep inside the Krylov grid, and the largest eigenvalue of $\mU_n$ starts to feel the finiteness of the Krylov grid~\footnote{Clearly, all eigenvalues of $\mU_n$ are unimodular if $n_* = \mathrm{dim} \, \mK$; however, they start approaching the unit circle as soon as Verblunsky coefficients saturate.}. One should also be careful if projected operator~$\mU_n$ is not normal, see~\cite{Duh:2026rak} for the discussion of this issue in the single-seed setting. 

\begin{figure}[t]
    \centering
    \includegraphics[width=\linewidth]{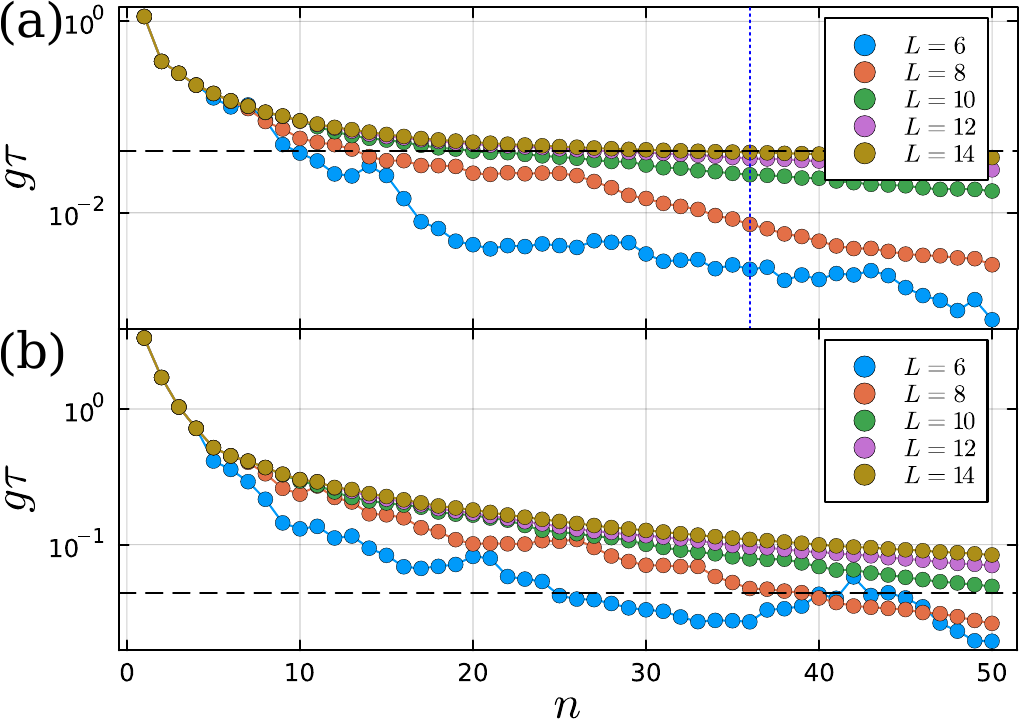}
    \caption{Liouvillian gap $g \tau = -\log |\lambda_\mathrm{max}|$ calculated as the largest eigenvalue of the evolution operator projected on the multi-seed (a) and standard CMV basis seeded by~$\sigma_1^x$ (b) in the chaotic kicked Ising chain~\eqref{eq:KIC}. Black dashed lines correspond to the value $g = 0.0682$ derived in~\cite{Mori:2023qbd} using a different approach for the same parameters of the model. Blue dotted line marks the step $n_*$, at which $L=14$ matrix Verblunsky coefficients saturate, i.e., finite-size effects become important.}
    \label{fig:RP}
\end{figure}

In integrable systems, eigenvalues of the projected evolution operator rapidly approach unity, so the corresponding eigenstates describe approximately conserved (likely non-trivial) quantities. In chaotic systems, the largest eigenvalue corresponds to the RP resonance; hence, the multi-seed Krylov construction reproduces other approaches to extracting these resonances from coarse-grained~$\mU$, including hard cut-off of Pauli string supports~\cite{Prosen:2002,Prosen:2007,Znidaric:2024hpw}, Lindbladian dissipation~\cite{Mori:2023qbd,Jacoby:2024ftp,Zhang:2024uxi}, and single-seed Krylov truncation~\cite{Duh:2026rak,Yeh:2024uib,Yeh:2025dsr}, e.g., see Fig.~\ref{fig:RP}. In general, multi-seed Krylov approach captures the spatial structure of the leading resonance more accurately and considerably improves its convergence rate comparing to the single-seed construction.

\textit{\textbf{Conclusion}}---To summarize, we have applied the multi-seed Krylov approach to discrete time unitary evolution and shown that it reliably distinguishes between integrable and chaotic dynamics. In chaotic systems (either with or without local conservation laws), simple seeding operators rapidly leak into the bath of complex operators, which is indicated by almost negligible back-scattering on the Krylov grid and the near-maximal growth of multi-seed Krylov complexity. In integrable systems, on the contrary, operators localize near the beginning of the Krylov grid, so the back-scattering is strong and the Krylov complexity is suppressed. Moreover, we have used the multi-seed Krylov approach to estimate the RP resonances of chaotic Floquet systems. This approach has much better convergence rate than the standard single-seed Krylov truncation and reproduces other known methods of estimating RP resonances, which makes it attractive from both theoretical and practical point of view.

There are many interesting open questions where multi-seed Krylov approach might be useful. First, it can help to confirm the thick-to-thin operator history transition, which was established for random in time unitary circuits~\cite{Nahum:2022ftl}, but has not yet been reproduced for random Floquet circuits. Keeping in mind that Floquet dynamics can be different from its random in time counterpart, e.g., see~\cite{Jonay:2022cwg,Yoshimura:2023tnm}, this question is far from trivial. Second, it looks promising to extend this approach to Floquet systems with dissipation, e.g., to random circuits with measurements. Finally, it would be interesting to apply this construction to better understand properties of out-of-time order correlators in interacting Floquet systems.

\textit{\textbf{Acknowledgments}}---I thank David Huse, Sarang Gopalakrishnan, and Aditi Mitra for helpful comments and reading the manuscript. I also thank Alex Jacoby, Anna Mazhar, and Elizaveta Trunina for fruitful discussions on related topics. The simulations presented in this article were performed on computational resources managed and supported by Princeton Research Computing, a consortium of groups including the Princeton Institute for Computational Science and Engineering (PICSciE) and Research Computing at Princeton University. The author used OpenAI ChatGPT 6 Astra and 6.1 Sol for checks of analytical calculations and code development and debugging. The author retains full responsibility for this work.

\bibliography{refs}

\end{document}


\title{Supplemental Material for ``Multi-seed Krylov complexity and Ruelle-Pollicott resonances of Floquet evolution''}

\maketitle

Here, we report some useful information supplementing the main text. In particular:
\begin{itemize}
    \item In section~\ref{sec:MOPUC}, we discuss the relation between the multi-seed Krylov basis and matrix orthogonal polynomials on the unit circle;
    \item In section~\ref{sec:RUC}, we estimate the asymptotic behavior of matrix Verblunsky coefficients in a random Floquet circuit.
\end{itemize}

\section{Matrix orthogonal polynomials on the unit circle}
\label{sec:MOPUC}

In this section, we establish the correspondence between the operators of the Krylov basis and matrix orthogonal polynomials on the unit circle following~\cite{Suchsland:2023cmb,Yeh:2025dsr}. First of all, it is obvious that there exists a linear transformation from the set of operator snapshots $\{ \mU^n \Omega \}$ and the Krylov basis $\{ \Omega_n \}$:
\beq \Omega_n = \sum_{k=0}^n \mU^k \Omega \, \kappa_{kn}, \eeq
where $\kappa$ is a block matrix (we assume that all blocks are square but possibly singular). Define the cross-correlation matrix $\mathbf{C}(t)$ and the corresponding spectral function $\mathbf{\Phi}(\omega)$ for operators $O_\alpha, O_\beta \in \Omega$:
\beq C_{\alpha \beta}(t) = \tr\left( O_\alpha^\dag \, \mU^t O_\beta \right) / \tr(\mathbb{1}), \qquad \Phi_{\alpha \beta}(e^{i \omega}) = \frac{1}{2\pi} \sum_{t = -\infty}^\infty C_{\alpha \beta}(t) e^{-i \omega t}. \eeq
Using orthogonality of Krylov basis operators and subtituing the definition of the spectral function, we readily obtain the orthogonality condition for the corresponding matrix polynomials $\mathbf{P}_i(z)$ with respect to the right inner product:
\beq \begin{aligned}
\delta_{ij} \delta_{\alpha \beta} &= \tr\left( \Omega_{i,\alpha}^\dag \Omega_{j,\beta} \right) / \tr(\mathbb{1}) = \sum_{n=0}^i \sum_{k=0}^j \sum_{\gamma, \epsilon} \bar{\kappa}_{i,\alpha;n,\gamma} \, C_{\gamma \epsilon}(k-n) \, \kappa_{k,\epsilon;j,\beta} \\
&= \int_{-\pi}^\pi d\omega \sum_{\gamma, \epsilon}\left( \sum_{n=0}^i e^{i \omega n} \kappa_{n,\gamma; i,\alpha} \right)^\dag  \Phi_{\gamma \epsilon}(e^{i \omega}) \left( \sum_{k=0}^j e^{i \omega k} \kappa_{j,\epsilon;k,\beta} \right) \\
&= \int_{-\pi}^\pi d\omega \, \mathbf{P}_i(e^{i \omega})^\dag \, \mathbf{\Phi}(e^{i\omega}) \, \mathbf{P}_j(e^{i \omega}).
\end{aligned} \eeq
So, the spectral function $\mathbf{\Phi}(e^{i \omega})$ defines the measure on the space of matrix orthogonal polynomials.

There is an even easier way to establish the relation $\Omega_n = \mathbf{P}_n(\mU) \Omega \leftrightarrow \mathbf{P}_n(z)$: according to the Verblunsky's theorem, any sequence of matrix Verblunsky coefficients determines a unique matrix measure and, hence, a sequence of matrix orthogonal polynomials. This theorem relies on the Bernstein-Szeg\H{o} approximation of the spectral measure~\cite{Damanik:2007}:
\beq \label{eq:Bernstein-Szego}
\mathbf{\Phi}(e^{i \omega}) = \lim_{n \to \infty} \mathbf{\Phi}_n(e^{i \omega}) \quad \text{with} \quad \mathbf{\Phi}_n(e^{i \omega}) = \frac{1}{2\pi} \left[ \mathbf{P}_n\!\left(e^{i\omega}\right) \mathbf{P}_n\!\left(e^{i\omega}\right)^\dag \right]^{-1} = \frac{1}{2\pi} \left[ \tilde{\mathbf{P}}_n\!\left(e^{i\omega}\right)^\dag \tilde{\mathbf{P}}_n\!\left(e^{i\omega}\right) \right]^{-1}, \eeq
where matrix polynomials $\mathbf{P}_n(e^{i \omega})$ are defined using Szeg\H{o} recurrence with the base $\mathbf{P}_0(e^{i \omega}) = \tilde{\mathbf{P}}_0(e^{i \omega}) = \mathbb{1}$ for a given sequence of matrix Verblunsky coefficients $\{ \alpha_n \}$:
\beq \begin{aligned}
    \mathbf{P}_{n+1}(z) &= \big( z \mathbf{P}_n(z) - \tilde{\mathbf{P}}_n(z) \alpha_n^\dag \big) \left(\mathbb{1} - \alpha_n \alpha_n^\dag \right)^{-1/2}, \\ 
    \tilde{\mathbf{P}}_{n+1}(z) &= \big( \tilde{\mathbf{P}}_n(z) - z \mathbf{P}_n(z) \alpha_n \big) \left(\mathbb{1} - \alpha_n^\dag \alpha_n \right)^{-1/2}.
\end{aligned} \eeq
It is straightforward to show that measure~\eqref{eq:Bernstein-Szego} generates the sequence of matrix Verblunsky coefficients $\tilde{\alpha}_k = \alpha_k$ for $k \le n$ and $\tilde{\alpha}_k = \mathbb{0}$ for $k > n$, so the original sequence (and measure) is recovered in the limit $n \to \infty$. The following relations are particularly helpful for restoring the coefficients:
\beq \begin{gathered}
    \alpha_n^\dag = - \left[ \tilde{\mathbf{P}}_{n+1}(0) \right]^{-1} \mathbf{P}_{n+1}(0), \\
    \tilde{\mathbf{P}}_{n+1}(0) = \big(\mathbb{1} - \alpha_0^\dag \alpha_0 \big)^{-1/2} \big(\mathbb{1} - \alpha_1^\dag \alpha_1 \big)^{-1/2} \cdots \big(\mathbb{1} - \alpha_n^\dag \alpha_n \big)^{-1/2}.
\end{gathered} \eeq

\section{Random Floquet circuit}
\label{sec:RUC}

In this section, we estimate the asymptotic behavior of matrix Verblunsky coefficients in a random Floquet circuit. For a rough approximation, we replace the evolution generated by this circuit with evolution described by a random in time unitary circuit~\cite{Nahum:2022ftl}. We expect that this approximation correctly captures qualitative behavior of the cross-correlation matrix and matrix Verblunsky coefficients at small velocities, but might produce wrong numerical constants and polynomial prefactors. First of all, we estimate the first-return probability to the simple operator subspace following the random walk on the space of increasingly wide Pauli strings~\cite{Nahum:2022ftl}:
\beq \label{eq:first-return}
K_{x,y}^{\alpha,\beta}(t) \approx \frac{A(v)}{t^2} e^{-2 s_\mathrm{eq} \mathcal{E}_2(v)t}, \qquad \mathcal{E}_2(v) = \frac{1}{\log q} \left( \log \frac{q^2+1}{q} + \frac{1+v}{2} \log \frac{1+v}{2} + \frac{1-v}{2} \log\frac{1-v}{2} \right), \eeq
where $t$ is the number of time steps (the number of Floquet periods in the original two-layer circuit is $t' = t/2$), $v = (x-y)/t$ is the velocity (note that $|v| < 1$ due to local structure of the evolution operator), $s_\mathrm{eq} = \log q$ is the equilibrium entropy density, $\mathcal{E}_2(v)$ is the entanglement line tension, $q$ is the local dimension, and $A(v)$ is an $\mO(1)$ slow function of $v$. The exponential decay of amplitudes $K(t)$ is explained by low probability of backward contraction of ballistically propagating Pauli sting ends, and the power-law prefactor of $K(t)$ reflects the fact that the right end of a Pauli string cannot pass through its left end (which restricts the random walk histories and further suppresses the first-return probability). Taking into account the translational invariance of $K(t)$ and resumming all first-return processes, we get the cross-correlation matrix of all simple operators $C_{x,y}^{\alpha,\beta}(t) = C_{x-y}^{\alpha,\beta}(t)$:
\beq C_x^{\alpha,\beta}(t) = \sum_{t'=1}^t \sum_{x'=-t'}^{t'} \sum_{\gamma=1,2,3} C_{x-x'}^{\alpha,\gamma}(t-t') K_{x'}^{\gamma, \beta}(t'). \eeq
Substituting into this equation the two-dimensional Laplace transform of the cross-correlation matrix:
\beq \mathbf{C}(z,k) = \sum_{t=0}^\infty \sum_{x=-t}^t \mathbf{C}_x(t) z^t e^{kx}, \eeq
we get that the first-return amplitude is related to the matrix Schur function of the corresponding system of orthogonal polynomials:
\beq \mathbf{C}(z,k) = \left[ \mathbb{1} - \mathbf{K}(z,k) \right]^{-1}, \qquad \text{hence}, \qquad \mathbf{f}(z,k) = \frac{1}{z} \mathbf{K}(z,k)^\dag. \eeq
There are two sources of non-analyticity in $z$ in this expression: the branch point of $\mathbf{K}(z,k)$ and the pole $\mathbf{K}(z,k) = \mathbb{1}$. The branch point $\lambda_b(k) = \left[ 2q \cosh(k/2) /(q^2+1)\right]^{-2}$ corresponds to the resummation of ``thick'' operator trajectories below the critical velocity~$v_c$, and the pole $\lambda_p(k)$ determines the contribution of a single ``thin'' trajectory to the decay of the cross-correlation matrix above~$v_c$~\cite{Nahum:2022ftl}. What is crucial to us now is that the asymptotic behavior of matrix Verblunsky coefficients is determined by the singularity of $\mathbf{C}(z)^{-1}$ closest to the unit circle~\cite{Damanik:2007,Geronimo:1989,Nevai:1989}:
\beq \limsup_{n \to \infty} |\alpha_n(k)|^{1/n} = \lambda_b(k), \eeq
where we used that the only singularity of the \textit{inverse} spectral function $\mathbf{C}(z)^{-1}$ is the branch point. Transforming back to the coordinate space and estimating the integral over $k$ in the saddle-point approximation, we obtain the following asymptotic behavior of matrix Verblunsky coefficients:
\beq \label{eq:alpha-decay}
(\alpha_n)_{x,y}^{\alpha, \beta} \sim e^{-s_\mathrm{eq} \mathcal{E}_2\left[(x-y)/t\right] t} = e^{-2 s_\mathrm{eq} \mathcal{E}_2\left[(x-y)/2t'\right] t'}. \eeq
where we restored the original two-layer circuit time $t' = t/2$ in the last identity. This gives Eq.~(12) from the main text. Note, however, that in random Floquet circuits, Verblunsky coefficients considerably fluctuate between different samples (and probably not self-averaging), so Eq.~\eqref{eq:alpha-decay} is valid only up to a polynomial prefactor and $\mO(1)$ factors in all its numerical constants. It is also unclear how Krylov dynamics can reproduce the thin-to-thick operator history transition established in~\cite{Nahum:2022ftl} if the asymptotic behavior of Verblunsky coefficients does not depend on the pole of the spectral function.

\bibliography{refs}